# Multidimensional Sleep Phenotypes and Incident Depressive and Anxiety Disorders: A Prospective Cohort Study of the China Kadoorie Biobank

Ying Dai, PhD[1*], Jie Zhong, PhD [1a], Xiangyu Zhai, PhD [1], Hye Ri Choi, PhD [1], Kris Yuet Wan Lok, PhD [1]

1 School of Nursing, LKS Faculty of Medicine, The University of Hong Kong

a Ying Dai and Jie Zhong contributed equally to the work.

* Corresponding author

**Corresponding author:**

Ying Dai, PhD, RN

Research Assistant Professor

School of Nursing

LKS Faculty of Medicine

The University of Hong Kong

Hong Kong SAR, China

+852-6645-1013 | yindai@hku.hk

**Funding:** The University of Hong Kong Seed Fund for Basic Research for New Staff 2025/26 (No. 2501262769).

# Abstract

Study Objectives: Sleep characteristics often co-occur, but most studies of depressive and anxiety disorders examined them separately. We identified multidimensional sleep phenotypes in Chinese adults and examined their prospective associations with clinically recorded depressive and anxiety disorders.

Methods: We included 512,724 China Kadoorie Biobank participants aged 30–79 years, recruited from ten Chinese regions in 2004–2008. Latent class analysis of seven baseline sleep indicators (sleep duration, difficulty initiating or maintaining sleep, early awakening, sleep medication use, daytime impairment, napping and snoring) identified phenotypes. Incident disorders were ascertained through linked health records. Region-stratified Cox models adjusted for sociodemographic characteristics estimated hazard ratios (HRs) with 95% CIs.

Results: Five phenotypes emerged: good sleepers with napping (54.0%), good sleepers without napping (32.9%), short sleepers with nocturnal symptoms (6.1%), nocturnal insomnia (5.0%) and insomnia with daytime impairment (1.9%). During a median 12.1-year follow-up, 832 depressive and 639 anxiety disorder events occurred. Compared with good sleepers with napping, insomnia with daytime impairment had the highest hazards of depressive (HR 3.54, 95% CI 2.69–4.66) and anxiety disorders (HR 3.47, 95% CI 2.56–4.71). Short sleepers with nocturnal symptoms and nocturnal insomnia also had higher hazards of both disorders. Further adjustment for chronic pain, healthcare coverage and passive smoking changed estimates little.

Conclusions: Phenotypes characterized by short sleep or insomnia symptoms, particularly insomnia with daytime impairment, were associated with incident depressive and anxiety disorders. Assessing sleep characteristics jointly may help identify adults at higher risk. Whether these phenotypes improve prediction or reflect causal effects remains to be established.

**Keywords:** Anxiety disorder; China Kadoorie Biobank; Cohort study; Depressive disorder; Sleep phenotype.

# Statement of Significance

Sleep problems often occur together, yet most studies of depression and anxiety examine one sleep characteristic at a time. In over 500,000 Chinese adults followed for about 12 years, we grouped people by their pattern of sleep duration, insomnia symptoms, daytime impairment, sleep medication use, napping and snoring. Three patterns marked by short sleep or insomnia symptoms were linked to later clinically recorded depressive and anxiety disorders. Adults with insomnia plus daytime impairment had about 3.5 times the hazard of either disorder compared with good sleepers who nap. Asking about several sleep characteristics together may help clinicians identify adults at higher risk. Future studies should test whether these patterns improve risk prediction and whether the links are causal.

# Introduction

Depressive and anxiety disorders are common and disabling. The Global Burden of Disease Study 2023 estimated that mental disorders accounted for 171 million disability-adjusted life-years in 2023, making them the fifth leading cause of disease burden worldwide.[1] In China, the China Mental Health Survey reported 12-month and lifetime prevalences of 5.0% and 7.6% for anxiety disorders and a 12-month prevalence of 3.6% for depressive disorders.[2,3] Access to care remains limited. Only 9.5% of adults with a 12-month depressive disorder received treatment, and 0.5% received adequate treatment.[3] Identifying modifiable risk factors that precede these disorders is therefore a priority.

Sleep is a promising target. Insomnia was long regarded mainly as a symptom of depression. It is now viewed as a transdiagnostic feature of many mental disorders and is most closely linked to depression.[4] Meta-analyses of longitudinal studies indicate that adults with insomnia have about twice the risk of developing depression as those without sleep difficulties.[5,6] Insomnia also predicts the onset of anxiety disorders. One meta-analysis reported pooled odds ratios of 2.83 for depression and 3.23 for anxiety.[7] Sleep duration matters as well. Both short and long sleep have been associated with an increased risk of depression.[8] Proposed explanations include hyperarousal, impaired emotion regulation and altered neuroplasticity.[7] In a meta-analysis of cohort and experimental studies, sleep disturbance, such as difficulty initiating or maintaining sleep or poor perceived sleep quality, was also associated with higher circulating levels of C-reactive protein and interleukin-6.[9] Sleep problems are also modifiable. In a randomized trial of older adults with insomnia, cognitive behavioral therapy for insomnia roughly halved the risk of incident or recurrent major depression compared with sleep education (hazard ratio 0.51).[10]

Most of these studies examined insomnia or sleep duration separately. Yet sleep health has several dimensions, including satisfaction, alertness, timing, efficiency and duration.[11] Counting adverse sleep features assumes that each contributes equally and additively, whereas specific combinations may carry distinct risks.[12] Insomnia with objectively short sleep is one such combination. It has been described as the most biologically severe phenotype of insomnia, with hyperarousal and cardiometabolic and neurocognitive morbidity.[13] In a prospective cohort, it carried the highest odds of incident depression.[14] In cross-sectional CKB data, associations with depression were also stronger when abnormal sleep duration co-occurred with self-reported sleep disturbances, namely difficulty initiating or maintaining sleep, early morning awakening or daytime dysfunction.[15] However, evidence on insomnia with short sleep comes largely from polysomnographic studies,[13,14] and self-reported profiles cannot establish physiological equivalence with that phenotype. Whether combinations of questionnaire-based sleep characteristics identify groups at higher risk of subsequent mental disorders in large populations remains unclear.

Person-centered methods such as latent class analysis address this problem. They identify groups of people who share response patterns, without specifying combinations in advance. Hoepel et al. applied latent class analysis to five harmonized self-reported sleep indicators in six US and Dutch cohorts of older adults.[16] Average and poor sleep health profiles emerged in all six cohorts, whereas other profiles appeared in only some. The poor sleep health profile, characterized by short, inefficient and low-quality sleep with daytime sleepiness, was associated with higher depressive symptoms over time.[16]

This evidence concerns symptom scores rather than diagnosed disorders. Anxiety has also received less attention than depression in prospective studies of insomnia.[7]

These gaps are relevant to China, where sleep behaviors differ in ways that matter for phenotype definition. Among CKB participants, 23% reported short sleep duration, 21% took daytime naps and 22% snored frequently.[17] Taking a nap after lunch is common in China and is culturally regarded as a healthy habit. However, napping has been proposed as both a protective and a risk factor for depression.[18] Snoring is a feature of obstructive sleep apnea.[18] Depressive and anxiety symptoms are common among patients with this condition, with pooled prevalences of 35% and 32%, respectively.[19] Previous CKB analyses have linked sleep duration, insomnia symptoms, napping and snoring with depression, but these analyses were cross-sectional.[15,18] Prospective CKB analyses have shown that insomnia symptoms predict incident cardiovascular disease.[20] Prospective associations between questionnaire-derived multidimensional sleep phenotypes and clinically recorded depressive and anxiety disorders in Chinese adults remain insufficiently characterized.

Using data from the CKB, a prospective cohort of more than 0.5 million adults from ten regions of China,[21] we aimed to identify multidimensional sleep phenotypes using latent class analysis of seven self-reported sleep indicators. These covered sleep duration, difficulty initiating or maintaining sleep, early morning awakening, sleep medication use, daytime impairment, daytime napping and snoring. We then examined the prospective associations of these phenotypes with incident depressive and anxiety disorders ascertained through linked health records. To aid interpretation, we also examined each sleep indicator separately. Finally, we examined cross-sectional associations with baseline self-reported psychological symptoms to complement the analysis of clinical endpoints.

## Research in context

### *Evidence before this study*

We searched PubMed from inception to November 14, 2026 without language restrictions, using the terms ("sleep" OR "insomnia" OR "nap*") AND ("latent class" OR "cluster*" OR "phenotype*" OR "profile*") AND ("depress*" OR "anxiety"). Meta-analyses of prospective studies show that insomnia roughly doubles the risk of depression and also predicts anxiety, and that both short and long sleep are associated with depression. Most of this evidence examined single sleep characteristics. Person-centered studies in US and Dutch cohorts identified multidimensional sleep profiles, and poor sleep health or persistent insomnia profiles were associated with depressive symptoms or chronic conditions. These studies used symptom scales or self-reported conditions rather than clinically recorded diagnoses, and few examined anxiety. In China, evidence on combined sleep characteristics and depression was cross-sectional.

### *Added value of this study*

To our knowledge, this is the first prospective study to identify multidimensional sleep phenotypes in a Chinese population and relate them to clinically recorded depressive and anxiety disorders. Among 512,724 adults followed for a median of 12.1 years, three phenotypes characterized by short sleep or insomnia symptoms had higher hazards of both disorders, and insomnia with daytime impairment had the highest hazards. Napping, which is common in China, did not distinguish risk among adults without sleep disturbance.

### *Implications of all the available evidence*

Combinations of short sleep, nocturnal symptoms and daytime impairment mark adults at higher risk of clinically recorded depressive and anxiety disorders. In China, where few adults with depressive disorders receive treatment, brief questions on these sleep characteristics could help identify people who need further assessment. Trials should test whether treating multidimensional insomnia prevents these disorders, and the phenotypes should be validated against objective sleep measures.

## Methods

### *Participants and design*

This prospective cohort study used data from the China Kadoorie Biobank (CKB), a large population-based cohort established to investigate the determinants of chronic diseases among Chinese adults. Details of its study design, recruitment procedures, baseline assessment, and long-term follow-up have been described previously.[21] Between 2004 and 2008, the CKB recruited 512,891 adults aged 30–79 years from ten geographically diverse regions of China, comprising five urban areas (Qingdao, Harbin, Haikou, Suzhou, and Liuzhou) and five rural areas (Sichuan, Gansu, Henan, Zhejiang, and Hunan). Participants were recruited through local communities. At baseline, trained interviewers collected information on sociodemographic characteristics, lifestyle behaviors, medical history, and sleep characteristics using standardized questionnaires.

Participants have been followed through electronic linkage, using their unique national identification numbers, to established disease and death registries and health insurance databases. These systems capture cause-specific mortality, major morbidity, and hospital admissions.[21]

The CKB dataset available for this analysis included 512,724 participants, all with complete data on the seven sleep indicators. For each outcome, participants were excluded if they had missing or invalid endpoint status or follow-up time, an outcome event recorded on or before baseline, or nonpositive follow-up time. No outcome events were recorded on or before baseline. One participant per outcome had nonpositive follow-up time, leaving 512,723 participants in each outcome analysis. Lifetime psychiatric history was not available. We used the baseline sleep assessment because it maximized the number of participants at risk and the length of follow-up. Sleep was reassessed in resurvey subsamples, but too few clinical events occurred after the resurveys to model transitions between phenotypes reliably. Administrative follow-up ended on 31 December 2018.

### *Assessment of sleep characteristics*

Sleep characteristics were assessed at baseline using seven self-reported indicators covering sleep duration, insomnia-related symptoms, daytime consequences, and habitual sleep behaviors. Sleep duration was assessed by asking participants how many hours they typically slept per day, including daytime naps. Responses were categorized into short sleep ($\leq 6$ hours), normal sleep (7–9 hours), and long sleep ($>9$ hours).

Four indicators referred to the preceding month and were coded as binary (no = 0, yes = 1). Difficulty initiating or maintaining sleep (hereafter delayed or fitful sleep) was defined as taking more than 30 minutes to fall asleep or waking during the night on ≥3 days/week. Early awakening was defined as waking early and being unable to fall back asleep on ≥3 days/week. Sleep medication use was defined as taking sleeping pills or herbal preparations ≥1 time/week. Daytime impairment was defined as difficulty staying alert while working, eating or meeting others on ≥3 days/week. Two habitual behaviors were also recorded: daytime napping (usually [0], summer only [1] or no [2]) and snoring (frequently [0], sometimes [1] or no/don’t know [2]). Napping was modeled separately from total daily sleep duration because it describes how sleep is distributed across the day. It is neither an additional measure of duration nor an insomnia symptom.

### ***Ascertainment of incident depressive and anxiety disorders***

Incident depressive and anxiety disorders were identified through the CKB's linked health outcome records using the International Classification of Diseases, Tenth Revision (ICD-10). Depressive disorders were defined using codes F32–F33.9, and anxiety disorders were defined using codes F40–F41.9.

For each outcome, incident disease status was determined using the CKB incident outcome indicator (OINC), which captures incident events from routine disease reporting and health insurance records. The associated event-date variable was used to determine the date of diagnosis among cases and the recorded censoring date among noncases. Follow-up time was calculated from the baseline assessment date to the respective event or censoring date. The CKB combined endpoint additionally includes death records that list the disorder as any cause of death (ODA) or as the final underlying cause (ODU). Disorders recorded only in death records were not counted as incident events.

### ***Assessment and coding of covariates***

Baseline sociodemographic characteristics were collected using standardized interviewer-administered questionnaires. The following variables were included as potential confounders. Sex was coded as male (0) or female (1). Age at recruitment was calculated from the participant's date of birth and baseline assessment date and expressed in years. Educational attainment was assessed as the highest level of schooling completed and categorized into six levels: no formal schooling (0), primary school (1), middle school (2), high school (3), technical school or college (4), and university (5). Annual household income was assessed by asking about total household income during the preceding year and categorized in Chinese yuan (CNY) as <2,500 (0), 2,500–4,999 (1), 5,000–9,999 (2), 10,000–19,999 (3), 20,000–34,999 (4), and ≥35,000 (5). Occupation was assessed as the participant's current occupation and categorized as agricultural or related worker (0), factory worker (1), administrator or manager (2), professional or technical worker (3), sales or service worker (4), retired (5), homemaker (6), self-employed (7), unemployed (8), and other or not stated (9). Marital status was categorized as married (0), widowed (1), separated or divorced (2), and never married (3). Household size was determined by asking how many people lived together in the participant's household and was analyzed as a continuous variable representing the number of household members. Recruitment region was coded as a ten-category geographical variable corresponding to the ten CKB study areas. Sex, education, household income, occupation, and marital status were entered into regression models as categorical variables, with the lowest numerical code serving as the reference category. Household size was entered as a continuous variable. Recruitment region was used to stratify the baseline hazard function rather than being included as a conventional regression covariate. Three further baseline covariates were used in post hoc analyses. These were chronic pain or discomfort that lasted ≥3 months in the preceding year and interfered with life (no/yes), healthcare coverage (no/yes) and frequency of passive smoking (never or almost never, occasionally [<1 time/week], 1–2 days/week, 3–5 days/week, or daily or almost every day). The dataset available for this analysis did not include physician-diagnosed medical history, activities of daily living, general medication use, active smoking, alcohol use, physical activity or body mass index.

### *Statistical analysis*

Baseline characteristics were summarized for the overall study population and by sleep phenotype. Continuous variables were expressed as means and standard deviations, while categorical variables were presented as frequencies and percentages.

Latent class analysis (LCA) was performed using the seven categorical baseline indicators. Napping was included because midday napping is common in China and may reflect a habitual sleep pattern rather than poor sleep health.[17,18] Models with two to six classes were fitted using an expectation–maximization algorithm, with 50 random starts per screening model. Identical response patterns were aggregated and weighted by their frequency. Model selection considered the Bayesian information criterion (BIC), the Akaike information criterion (AIC), entropy, class size, posterior classification probabilities and interpretability. The five-class solution was retained and refitted using 200 random starts. Each participant was assigned to the class with the highest posterior probability, and conditional response probabilities guided the descriptive labels. Good sleepers with napping served as the reference group because this was the largest low-disturbance group and because napping is culturally common in China. It was not chosen for having the lowest observed hazard. The models assumed that indicators were conditionally independent within classes. The labels describe predominant response patterns and are not clinical diagnoses.

Associations between sleep phenotypes and incident depressive and anxiety disorders were examined using Cox proportional hazards regression. Attained age was used as the underlying time scale, with delayed entry at age at recruitment. Baseline hazard functions were stratified by recruitment region, and tied event times were handled using the Efron method. Two models were estimated: Model 1 adjusted for sex, while Model 2 additionally adjusted for educational attainment, household income, occupation, marital status, and household size. Model 2 was designated as the primary model. Associations were expressed as hazard ratios (HRs) with 95% confidence intervals (CIs). Overall associations between sleep phenotypes and each outcome were evaluated using likelihood-ratio tests, with Holm correction applied across the two primary outcome-level tests. The proportional hazards assumption was assessed using scaled Schoenfeld residuals and corresponding statistical tests.

Three sensitivity analyses were conducted. First, a two-year landmark analysis restricted the sample to participants who remained event-free and under observation two years after recruitment, with follow-up beginning at the landmark. Second, analyses were repeated after excluding participants reporting corresponding psychological symptoms at baseline. For depressive disorders, the exclusion was based on any of four symptoms: depressed mood, loss of interest, appetite loss associated with hopelessness, or feelings of worthlessness. For anxiety disorders, the exclusion was based on any of three symptoms: prolonged anxiety, panic attacks, or phobic symptoms. Third, uncertainty in latent class assignment was addressed using a pseudo-class approach. Class membership was repeatedly sampled from participants' posterior membership probabilities across 20 draws. Fully adjusted Cox models were fitted for each draw, and the resulting log-HR estimates and variances were pooled.

In secondary analyses, each of the seven individual sleep indicators was examined separately in relation to incident depressive and anxiety disorders using the same covariate adjustments as Model 2. Overall associations were assessed using likelihood-ratio tests, with Holm correction applied across the seven sleep-indicator tests within each outcome.

Three post hoc analyses assessed the robustness of the findings. First, Cox models were further adjusted for chronic pain, healthcare coverage and passive-smoking frequency, and Model 2 was refitted in the same complete-case sample for comparison. Second, we audited the endpoint records of the full baseline cohort. We compared the incident outcome indicator used in the main analysis with the combined endpoint and checked for records dated on or before baseline or with missing dates. These records capture recorded diagnoses only and do not establish lifetime psychiatric history. We also refitted Model 2 for depressive disorders with the combined endpoint as the outcome. This was not needed for anxiety disorders, for which the two endpoints were identical. Third, we refitted a six-class solution using 200 random starts. Its reference class was chosen independently of outcomes as the class with the lowest summed conditional probabilities of short or long sleep, delayed or fitful sleep, early awakening, sleep medication use and daytime impairment. The five-class and six-class models were compared on fit statistics, conditional response probabilities, class sizes and the cross-tabulation of class assignments. Cox models were then repeated with the six-class exposure and Model 2 adjustment.

Cross-sectional logistic regression examined four self-reported baseline outcomes, each coded yes or no. Depressed mood was defined as a period of $\geq 2$ weeks in the preceding 12 months of feeling much sadder or more depressed than usual. Persistent anxiety was defined as $\geq 1$ month of worry, tension or anxiety in the preceding 12 months that interfered with life. The other two outcomes were the depressive and anxiety symptom clusters described above. Models adjusted for age at recruitment, recruitment region and the Model 2 covariates, and estimated odds ratios (ORs) with Wald 95% CIs. Holm correction was applied across the four outcome-level likelihood-ratio tests. These analyses were exploratory and did not concern incident clinical disorders.

All statistical tests were two-sided, with a significance level of 0.05. Analyses were conducted using R version 4.5.2.

### ***Role of the funding source***

The funders of the study had no role in study design, data collection, data analysis, data interpretation, or writing of the report.

# Results

## *Participant characteristics and sleep phenotypes*

The 512,724 participants had a mean age of 52.03 years (SD 10.68), and 59.0% were women. Five phenotypes were identified (Table 1; Table S1; Figure 1): good sleepers with napping (54.0%), good sleepers without napping (32.9%), short sleepers with nocturnal symptoms (6.1%), nocturnal insomnia (5.0%) and insomnia with daytime impairment (1.9%).

Both good-sleeper groups had low probabilities of insomnia symptoms (about 0.02) and differed mainly in napping. Short sleepers with nocturnal symptoms had a short-sleep probability of 0.986, moderate probabilities of delayed or fitful sleep (0.364) and early awakening (0.505), and almost no medication use or daytime impairment. Nocturnal insomnia was dominated by delayed or fitful sleep (0.994), and a daytime impairment probability of 0.157. Insomnia with daytime impairment had the broadest profile, including early awakening (0.964), short sleep (0.768) and daytime impairment (0.494) (Figure 1; Table S2).

## *Incident depressive and anxiety disorders*

Over a median follow-up of 12.1 years (interquartile range 11.1–13.1), 832 depressive and 639 anxiety disorder events occurred among 512,723 participants. Crude rates were 1.39 and 1.06 per 10,000 person-years, highest for insomnia with daytime impairment (5.49 and 4.54; Table 2).

Sleep phenotype was associated with both outcomes (Holm-adjusted $p < 0.001$). Compared with good sleepers with napping, HRs for depressive and anxiety disorders were 1.44 (95% CI 1.10–1.89) and 1.64 (1.26–2.14) for short sleepers with nocturnal symptoms, 2.32 (1.82–2.96) and 1.67 (1.23–2.26) for nocturnal insomnia, and 3.54 (2.69–4.66) and 3.47 (2.56–4.71) for insomnia with daytime impairment. Good sleepers without napping did not differ significantly from the reference group (Table 2; Figure 2).

## *Sensitivity and secondary analyses*

Associations were similar in the landmark and baseline symptom-exclusion analyses. In the pseudo-class analysis, HRs for insomnia with daytime impairment were attenuated but remained elevated (depressive disorders: 2.85, 95% CI 2.12–3.82; anxiety disorders: 2.65, 95% CI 1.88–3.72). For short sleepers with nocturnal symptoms, the CI for depressive disorders included the null (HR 1.32, 95% CI 0.98–1.76; Table S3).

In single-indicator models, short sleep, delayed or fitful sleep, early awakening, sleep medication use and daytime impairment were each associated with both outcomes. Long sleep, napping and snoring were not (Table S4). The proportional hazards assumption held for the phenotype term (Table S5).

Further adjustment for chronic pain, healthcare coverage and passive smoking changed the estimates little. No endpoint record was dated on or before baseline. The combined depression endpoint, which added 32 records found only in death records, gave similar estimates (insomnia with daytime impairment: HR 3.53, 95% CI 2.69–4.62; Table S6).

Cross-sectionally, the three disturbed-sleep phenotypes had higher odds of baseline depressed mood and persistent anxiety. Odds were highest for insomnia with daytime impairment (depressed mood: OR 7.18, 95% CI 6.73–7.67; persistent anxiety: OR 12.07, 95% CI 10.80–13.50; Table S7).

The six-class model had a lower BIC but a lower minimum class posterior probability than the five-class model. Its highest-hazard class (1.4%) combined short sleep, delayed or fitful sleep and early awakening (depressive disorders: HR 4.33, 95% CI 3.27–5.72; anxiety disorders: HR 3.90, 95% CI 2.82–5.41) and included 60.2% of the five-class insomnia with daytime impairment group (Table S8).

## Discussion

### *Principal findings*

In this prospective cohort of more than 0.5 million Chinese adults, three sleep phenotypes characterized by short sleep or insomnia symptoms were associated with higher hazards of clinically recorded depressive and anxiety disorders. Associations were strongest for insomnia with daytime impairment, a group that also had high probabilities of short sleep and early awakening. For this phenotype, associations persisted in the landmark, symptom-exclusion and pseudo-class analyses and changed little with further covariate adjustment or when depression recorded only on death records was counted as an event. The same three phenotypes also had higher odds of psychological symptoms at baseline. Hazards did not differ significantly between the two low-disturbance groups, which differed mainly in napping. This does not establish that their risks are equivalent.

### *Comparison with previous studies*

These findings are consistent with longitudinal evidence linking insomnia to depressive and anxiety disorders.[5–7] They also extend person-centered research. Hoepel et al. found that average and poor sleep health profiles recurred across six cohorts, and the poor profile was associated with higher depressive symptoms over time. Other profiles did not appear in every cohort.[16] In the US MIDUS cohort, Lee et al. identified good sleepers, insomnia sleepers, weekend catch-up sleepers and nappers from self-reported sleep measures. Being an insomnia sleeper at both assessments was associated with a higher risk of chronic conditions, including depression.[22] Our analysis likewise separated low-disturbance from insomnia-related profiles, but it used different indicators and clinically recorded psychiatric outcomes. Our highest-hazard phenotype also resembles insomnia with objectively short sleep.[13,14] Self-report data point the same way. In an Australian panel study of people with elevated mental health symptoms, those reporting both insomnia and short sleep had the highest odds of a chronic symptom course.[23] Even so, self-reported total daily sleep cannot establish equivalence with the polysomnographic phenotype, and our labels are not diagnoses. Validation against sleep diaries, actigraphy and polysomnography in an independent sample is needed.

The nocturnal insomnia group had a larger point estimate for depressive than for anxiety disorders, whereas short sleepers with nocturnal symptoms had similar estimates for both. This pattern fits prior evidence. Insomnia is an established predictor of depression,[5,6] short sleep predicts anxiety as well as depression,[24] and experimental sleep loss increases next-day anxiety.[25] However, the confidence intervals overlapped, and differences between outcomes were not formally tested. The pseudo-class analysis also attenuated some estimates, particularly the estimate for depressive disorders among short sleepers with nocturnal symptoms, whose CI then included the null. Classification error can bias classify-analyze estimates,[26] and sampling class membership from posterior probabilities based on sleep responses alone does not fully correct this bias. These outcome differences should therefore not be read as evidence of disorder-specific mechanisms.

Napping did not distinguish risk among low-disturbance sleepers, and napping frequency was not associated with either outcome in the single-indicator models. A cross-sectional CKB analysis linked napping with depression,[18] and a meta-analysis reported a modest but heterogeneous association.[27] Napping after lunch is culturally regarded as healthy in China,[18] and cross-sectional associations may partly reflect existing illness. Long sleep was not associated with either outcome, consistent with a recent meta-analysis.[24] In the Singapore Chinese Health Study, long sleep in midlife did not predict later depressive symptoms but co-occurred with them in late life.[28] Long sleep may therefore partly reflect concurrent illness, although our data cannot test this. Self-reported snoring is an imprecise marker of obstructive sleep apnea, which may explain its null association.

Sleep medication use showed the strongest single-indicator associations, with HRs of 6.96 for depressive disorders and 4.42 for anxiety disorders. Medication use may mark severe or persistent insomnia, emerging psychiatric symptoms or closer contact with health services. Confounding by indication is therefore a major concern. The measure was binary, included herbal preparations and did not record drug class, dose or indication. These estimates cannot show that the medications themselves cause harm.

Proposed mechanisms include hyperarousal and impaired emotion regulation,[7] inflammation[9] and stress-system activation in insomnia with short sleep.[13] These pathways may be most active when short sleep and several insomnia symptoms co-occur. Reverse causation is also plausible. Insomnia often heralds depression,[5] and the relationships appear bidirectional.[29] However, associations persisted after the two-year landmark and after excluding participants with baseline symptoms. These analyses reduce, but cannot remove, the influence of reverse causation and prior psychiatric vulnerability. The cross-sectional symptom analyses show that sleep and mental health difficulties co-occurred at baseline but cannot establish which came first.

### *Strengths and limitations*

The study has several strengths. The large sample size and recruitment across ten geographically diverse Chinese regions provided an opportunity to investigate multidimensional sleep patterns in a population with heterogeneous sleep behaviors. The prospective design established the temporal ordering of baseline sleep characteristics and subsequent recorded clinical outcomes. Furthermore, the use of linked health records enabled the investigation of incident depressive and anxiety disorders rather than relying exclusively on contemporaneous self-reported symptoms. The application of LCA allowed multiple sleep characteristics to be examined jointly, while sensitivity analyses addressing early events, baseline psychological symptoms, and classification uncertainty strengthened the assessment of robustness.

Several limitations should also be acknowledged. First, sleep characteristics were self-reported and assessed only at baseline. Changes in sleep duration, insomnia symptoms, or other sleep behaviors during follow-up were not captured, potentially resulting in exposure misclassification. Although repeated sleep assessments were available for a subset of CKB participants, the limited number of subsequent depressive and anxiety disorder events precluded reliable analyses of changes in sleep phenotypes in relation to these clinical outcomes. In the resurvey subsamples, only 33 depressive and 17 anxiety disorder events occurred after the first resurvey, and 19 and 14 after the second. Second, the available sleep indicators did not comprehensively capture all dimensions of sleep health, such as sleep regularity, circadian timing, or objectively measured sleep efficiency. In addition, snoring was self-reported, and the questionnaire did not establish the presence of obstructive sleep apnea.

Third, depressive and anxiety disorders were identified from linked health records, which may preferentially capture individuals receiving hospital-based care and miss less severe, undiagnosed, or community-managed cases. The relatively small number of recorded events, despite the large cohort, suggests that the observed incidence should not be interpreted as the population incidence of all depressive or anxiety disorders. Accordingly, the findings may be more directly applicable to clinically recorded disorders than to the full spectrum of mental health symptoms. The cross-sectional symptom analyses complement, but cannot validate, the prospective findings. Fourth, although models adjusted for several sociodemographic characteristics, residual confounding from unmeasured or incompletely controlled factors, including physical illness, lifestyle characteristics, psychosocial stress, and prior psychiatric vulnerability, remains possible. Further adjustment for chronic pain, healthcare coverage and passive smoking changed the estimates little. However, the dataset available for this analysis did not include lifetime psychiatric history, multimorbidity, activities of daily living, general medication use, body mass index, active smoking, alcohol use or physical activity. The endpoint audit found no diagnoses recorded on or before baseline, but earlier disorders may have gone unrecorded. The observational design also precludes causal inference.

Finally, latent classes are data-derived constructs whose number and composition depend on the selected indicators and model specifications. Although the five-class solution was retained for interpretability and parsimony, the six-class solution had a lower BIC, and some phenotypes showed greater classification uncertainty than others. The best log-likelihood was not replicated across 200 random starts in either the five-class or the six-class model. In the six-class model, most of the insomnia with daytime impairment phenotype formed the highest-hazard class, characterized by short sleep, nocturnal symptoms and daytime impairment. The remainder moved mainly to a class dominated by early awakening, and the nocturnal insomnia group was spread across several classes. Higher hazards with combined sleep disturbances were thus consistent across models, but class membership was not stable. The generalizability and stability of the identified phenotypes therefore require validation in independent populations. Hoepel et al. illustrate one approach, fitting identical models in several cohorts and matching the resulting profiles.[16] Moreover, the present study did not formally establish whether phenotype membership improves risk prediction beyond the individual sleep indicators.

### *Implications for practice and research*

Short sleep, nocturnal symptoms, sleep medication use and daytime impairment were each associated with both outcomes, whereas long sleep, napping and snoring were not. Brief questions on these features could therefore help identify adults at higher risk. However, the present associations do not establish a screening tool. Absolute rates were low even in the highest-hazard phenotype, at 5.49 and 4.54 per 10,000 person-years, so the yield of screening would need evaluation. Cognitive behavioral therapy for insomnia reduced incident and recurrent major depression in older adults with insomnia.[10] Trials should test whether treating multidimensional insomnia prevents clinically diagnosed disorders in Chinese adults. Future studies should also use repeated and objective measures, including sleep regularity, which independently predicted depression and anxiety in the UK Biobank.[30]

## Conclusion

In this large cohort of Chinese adults, latent class analysis identified five questionnaire-based sleep phenotypes. The three phenotypes characterized by short sleep or insomnia symptoms were associated with higher hazards of subsequent clinically recorded depressive and anxiety disorders. The association was strongest for insomnia with daytime impairment. Hazards did not differ significantly between good sleepers with and without napping. Assessing several sleep characteristics together may help identify adults at higher risk. Whether these phenotypes improve prediction, reflect causal effects and replicate in other populations requires further study.

### *Contributors*

Ying Dai: Writing – review & editing, Writing – original draft, Software, Project administration, Methodology, Investigation, Funding acquisition, Formal analysis, Data curation, Conceptualization. Jie Zhong: Writing – review & editing, Methodology, Conceptualization. Xiangyu Zhai: Writing – review & editing, Methodology, Formal analysis. Hye Ri Choi: Writing – review & editing, Methodology. Kris Yuet Wan Lok: Writing – review & editing, Project administration, Methodology, Conceptualization.

### *Data sharing*

The CKB data are available to bona fide researchers through the CKB data access process https://ckbiobank.cn/. This study used data from the China Kadoorie Biobank under data access request DAR-2026-00444.

### *Declaration of interests*

We declare no competing interests.

### *Acknowledgments*

None.

### *Declaration of generative AI use*

Claude (Opus 5.5) was used for grammar checking and editing.

# References

1. GBD 2023 Mental Disorder Collaborators. Updated trends in the global prevalence and burden of mental disorders, 1990–2023: a systematic analysis for the Global Burden of Disease Study 2023. *Lancet*. 2026;407(10543):2040–2064. doi:10.1016/S0140-6736(26)00519-2

2. Huang Y, Wang Y, Wang H, et al. Prevalence of mental disorders in China: a cross-sectional epidemiological study. *Lancet Psychiatry*. Mar 2019;6(3):211–224. doi:10.1016/s2215-0366(18)30511-x

3. Lu J, Xu X, Huang Y, et al. Prevalence of depressive disorders and treatment in China: a cross-sectional epidemiological study. *Lancet Psychiatry*. Nov 2021;8(11):981–990. doi:10.1016/s2215-0366(21)00251-0

4. Riemann D, Krone LB, Wulff K, Nissen C. Sleep, insomnia, and depression. *Neuropsychopharmacology*. Jan 2020;45(1):74–89. doi:10.1038/s41386-019-0411-y

5. Baglioni C, Battagliese G, Feige B, et al. Insomnia as a predictor of depression: a meta-analytic evaluation of longitudinal epidemiological studies. *J Affect Disord*. Dec 2011;135(1-3):10–9. doi:10.1016/j.jad.2011.01.011

6. Li L, Wu C, Gan Y, Qu X, Lu Z. Insomnia and the risk of depression: a meta-analysis of prospective cohort studies. *BMC Psychiatry*. Nov 5 2016;16(1):375. doi:10.1186/s12888-016-1075-3

7. Hertenstein E, Feige B, Gmeiner T, et al. Insomnia as a predictor of mental disorders: A systematic review and meta-analysis. *Sleep Med Rev*. Feb 2019;43:96–105. doi:10.1016/j.smrv.2018.10.006

8. Zhai L, Zhang H, Zhang D. Sleep duration and depression among adults: a meta-analysis of prospective studies. *Depress Anxiety*. Sep 2015;32(9):664–70. doi:10.1002/da.22386

9. Irwin MR, Olmstead R, Carroll JE. Sleep Disturbance, Sleep Duration, and Inflammation: A Systematic Review and Meta-Analysis of Cohort Studies and Experimental Sleep Deprivation. *Biol Psychiatry*. Jul 1 2016;80(1):40–52. doi:10.1016/j.biopsych.2015.05.014

10. Irwin MR, Carrillo C, Sadeghi N, Bjurstrom MF, Breen EC, Olmstead R. Prevention of Incident and Recurrent Major Depression in Older Adults With Insomnia: A Randomized Clinical Trial. *JAMA Psychiatry*. Jan 1 2022;79(1):33–41. doi:10.1001/jamapsychiatry.2021.3422

11. Buysse DJ. Sleep Health: Can We Define It? Does It Matter? *Sleep*. 2014;37(1):9–17. doi:10.5665/sleep.3298

12. Wallace ML, Buysse DJ, Redline S, et al. Multidimensional Sleep and Mortality in Older Adults: A Machine-Learning Comparison With Other Risk Factors. *J Gerontol A Biol Sci Med Sci*. Nov 13 2019;74(12):1903–1909. doi:10.1093/gerona/glz044

13. Vgontzas AN, Fernandez-Mendoza J, Liao D, Bixler EO. Insomnia with objective short sleep duration: the most biologically severe phenotype of the disorder. *Sleep Med Rev*. Aug 2013;17(4):241–54. doi:10.1016/j.smrv.2012.09.005

14. Fernandez-Mendoza J, Shea S, Vgontzas AN, Calhoun SL, Liao D, Bixler EO. Insomnia and incident depression: role of objective sleep duration and natural history. *J Sleep Res*. Aug 2015;24(4):390–8. doi:10.1111/jsr.12285

15. Sun X, Zheng B, Lv J, et al. Sleep behavior and depression: Findings from the China Kadoorie Biobank of 0.5 million Chinese adults. *J Affect Disord*. Mar 15 2018;229:120–124. doi:10.1016/j.jad.2017.12.058

16. Hoepel SJW, Oryshkewych N, Barnes LL, et al. Sleep health profiles across six population-based cohorts and recommendations for validating clustering models. *Sleep Health*. Jun 2025;11(3):371–381. doi:10.1016/j.sleh.2025.01.012

17. Chen Y, Kartsonaki C, Clarke R, et al. Characteristics and correlates of sleep duration, daytime napping, snoring and insomnia symptoms among 0.5 million Chinese men and women. *Sleep Med*. Apr 2018;44:67–75. doi:10.1016/j.sleep.2017.11.1131

18. Liu Y, Peng T, Zhang S, Tang K. The relationship between depression, daytime napping, daytime dysfunction, and snoring in 0.5 million Chinese populations: exploring the effects of socio-economic status and age. *BMC Public Health*. Jun 19 2018;18(1):759. doi:10.1186/s12889-018-5629-9

19. Garbarino S, Bardwell WA, Guglielmi O, Chiorri C, Bonanni E, Magnavita N. Association of anxiety and depression in obstructive sleep apnea patients: A systematic review and meta-analysis. *Behavioral Sleep Medicine*. 2020;18(1):35–57. doi:10.1080/15402002.2018.1545649

20. Zheng B, Yu C, Lv J, et al. Insomnia symptoms and risk of cardiovascular diseases among 0.5 million adults: A 10-year cohort. *Neurology*. Dec 3 2019;93(23):e2110–e2120. doi:10.1212/wnl.0000000000008581

21. Chen Z, Chen J, Collins R, et al. China Kadoorie Biobank of 0.5 million people: survey methods, baseline characteristics and long-term follow-up. *Int J Epidemiol*. Dec 2011;40(6):1652–66. doi:10.1093/ije/dyr120

22. Lee S, Smith CE, Wallace ML, et al. Ten-Year Stability of an Insomnia Sleeper Phenotype and Its Association With Chronic Conditions. *Psychosom Med*. 2024;86(4):289–297. doi:10.1097/PSY.0000000000001288

23. Biddle DJ, Hermens DF, Lallukka T, Aji M, Glozier N. Insomnia symptoms and short sleep duration predict trajectory of mental health symptoms. *Sleep Med*. 2019;54:53–61. doi:10.1016/j.sleep.2018.10.008

24. Zhang J, He M, Wang X, Jiang H, Huang J, Liang S. Association of sleep duration and risk of mental disorder: a systematic review and meta-analysis. *Sleep Breath*. Mar 2024;28(1):261–280. doi:10.1007/s11325-023-02905-1

25. Ben Simon E, Rossi A, Harvey AG, Walker MP. Overanxious and underslept. *Nat Hum Behav*. Jan 2020;4(1):100–110. doi:10.1038/s41562-019-0754-8

26. Bray BC, Lanza ST, Tan X. Eliminating Bias in Classify-Analyze Approaches for Latent Class Analysis. *Struct Equ Modeling*. Jan 2015;22(1):1–11. doi:10.1080/10705511.2014.935265

27. Li L, Zhang Q, Zhu L, et al. Daytime naps and depression risk: A meta-analysis of observational studies. *Front Psychol*. 2022;13:1051128. doi:10.3389/fpsyg.2022.1051128

28. Li H, Tai BC, Pan A, Koh WP. Association between sleep duration from midlife to late life and the risk of depressive symptoms: the Singapore Chinese Health Study. *BJPsych Open*. Oct 11 2024;10(6):e179. doi:10.1192/bjo.2024.772

29. Jansson-Fröjmark M, Lindblom K. A bidirectional relationship between anxiety and depression, and insomnia? A prospective study in the general population. *J Psychosom Res*. Apr 2008;64(4):443–9. doi:10.1016/j.jpsychores.2007.10.016

30. Li DR, Li ZX, Li MH, et al. Regular sleep patterns, not just duration, critical for mental health: association of accelerometer-derived sleep regularity with incident depression and anxiety. *Psychol Med*. Aug 15 2025;55:e239. doi:10.1017/s0033291725101281

# Tables

## Table 1. Baseline characteristics by five latent sleep phenotypes

| Characteristic | P1 | P2 | P3 | P4 | P5 |
| --- | --- | --- | --- | --- | --- |
| Participants, n (%) | 277,110 (54.0%) | 168,559 (32.9%) | 31,364 (6.1%) | 25,748 (5.0%) | 9,943 (1.9%) |
| Age, years | 51.83 (10.74) | 51.12 (10.44) | 56.31 (10.25) | 53.86 (10.69) | 54.62 (10.36) |
| Women, n (%) | 151,899 (54.8%) | 104,984 (62.3%) | 20,827 (66.4%) | 17,351 (67.4%) | 7,458 (75.0%) |
| Household size | 3.87 (1.51) | 3.71 (1.44) | 3.65 (1.60) | 3.77 (1.57) | 3.49 (1.52) |
| Sleep duration, h | 7.79 (1.16) | 7.39 (1.11) | 5.17 (0.93) | 6.38 (1.56) | 5.32 (1.56) |
| Depressive symptoms, n (%) | 6,264 (2.3%) | 3,408 (2.0%) | 2,096 (6.7%) | 2,291 (8.9%) | 1,479 (14.9%) |
| Anxiety symptoms, n (%) | 6,377 (2.3%) | 2,276 (1.4%) | 1,089 (3.5%) | 1,426 (5.5%) | 1,226 (12.3%) |

Note: P1, good sleepers with napping; P2, good sleepers without napping; P3, short sleepers with nocturnal symptoms; P4, nocturnal insomnia; P5, insomnia with daytime impairment. Data are mean (SD) or n (%). Labels describe predominant characteristics, not diagnoses. Baseline symptom clusters are not clinical endpoints.

**Table 2. Crude incidence and associations with incident depressive and anxiety disorders**

| Outcome | Sleep phenotype | Events | Rate / 10,000 PY | Model 1 HR (95% CI) | Model 2 HR (95% CI) |
| --- | --- | --- | --- | --- | --- |
| Depressive disorders | Good sleepers with napping | 336 | 1.04 | Reference | Reference |
| | Good sleepers without napping | 286 | 1.44 | 0.89 (0.75–1.05) | 0.90 (0.76–1.06) |
| | Short sleepers with nocturnal symptoms | 65 | 1.82 | 1.41 (1.07–1.84) | 1.44 (1.10–1.89) |
| | Nocturnal insomnia | 81 | 2.69 | 2.29 (1.79–2.92) | 2.32 (1.82–2.96) |
| | Insomnia with daytime impairment | 64 | 5.49 | 3.48 (2.64–4.57) | 3.54 (2.69–4.66) |
| Anxiety disorders | Good sleepers with napping | 255 | 0.79 | Reference | Reference |
| | Good sleepers without napping | 206 | 1.03 | 0.98 (0.81–1.19) | 0.99 (0.82–1.21) |
| | Short sleepers with nocturnal symptoms | 74 | 2.07 | 1.52 (1.16–1.98) | 1.64 (1.26–2.14) |
| | Nocturnal insomnia | 51 | 1.69 | 1.60 (1.18–2.16) | 1.67 (1.23–2.26) |
| | Insomnia with daytime impairment | 53 | 4.54 | 3.30 (2.43–4.47) | 3.47 (2.56–4.71) |

Note: PY, person-years; HR, hazard ratio; CI, confidence interval. Model 1: sex-adjusted, stratified by region. Model 2: additionally adjusted for education, household income, occupation, marital status and household size; attained age was the time scale. Reference: good sleepers with napping. Overall likelihood-ratio tests remained significant after Holm correction ($p < 0.001$).

# Figures

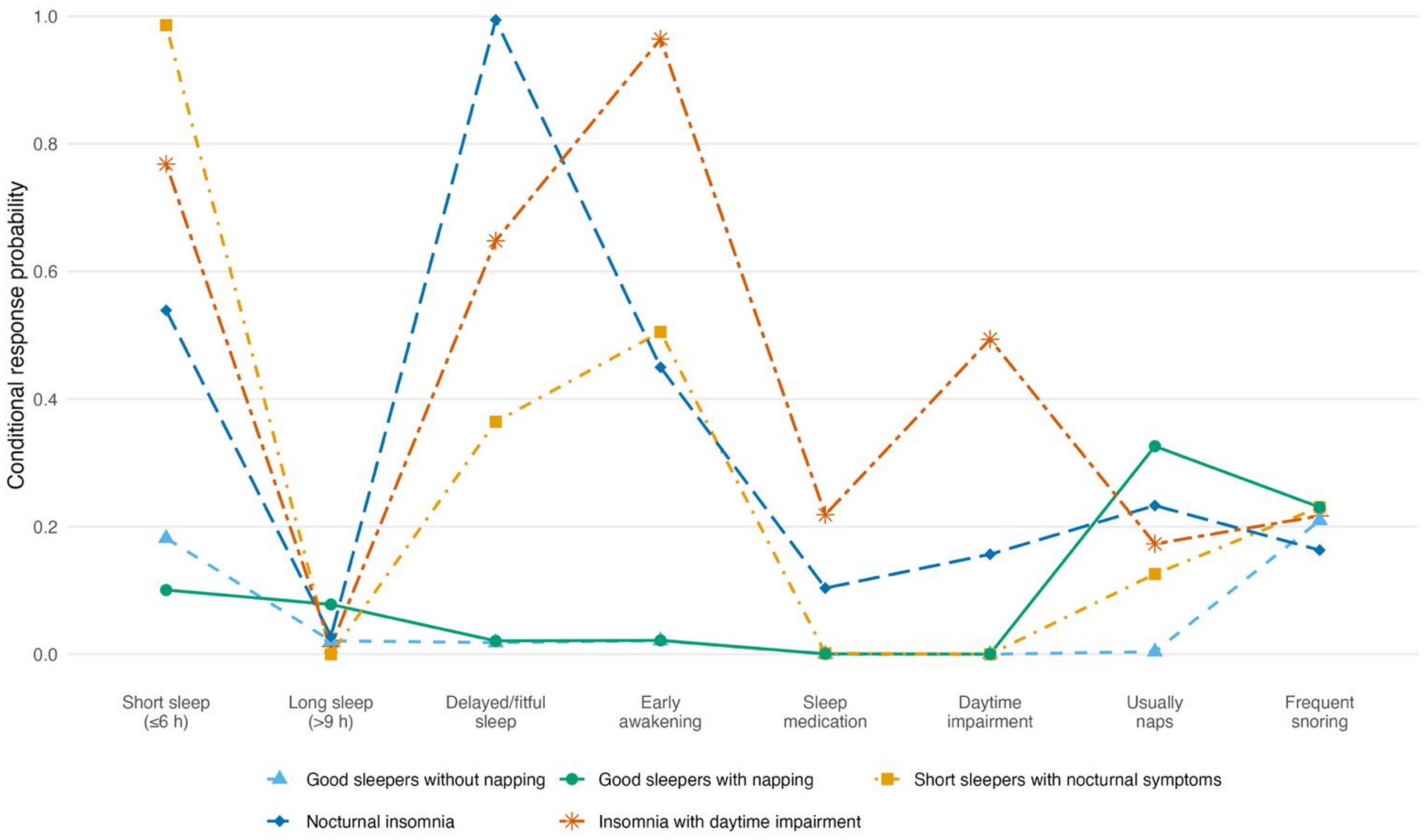

Figure 1. Conditional response probabilities across five sleep phenotypes. The figure shows eight response categories from the seven baseline indicators. Lines connecting the categories are for visual comparison only. Good sleepers without napping are listed first, but good sleepers with napping remain the reference group in all Cox models.

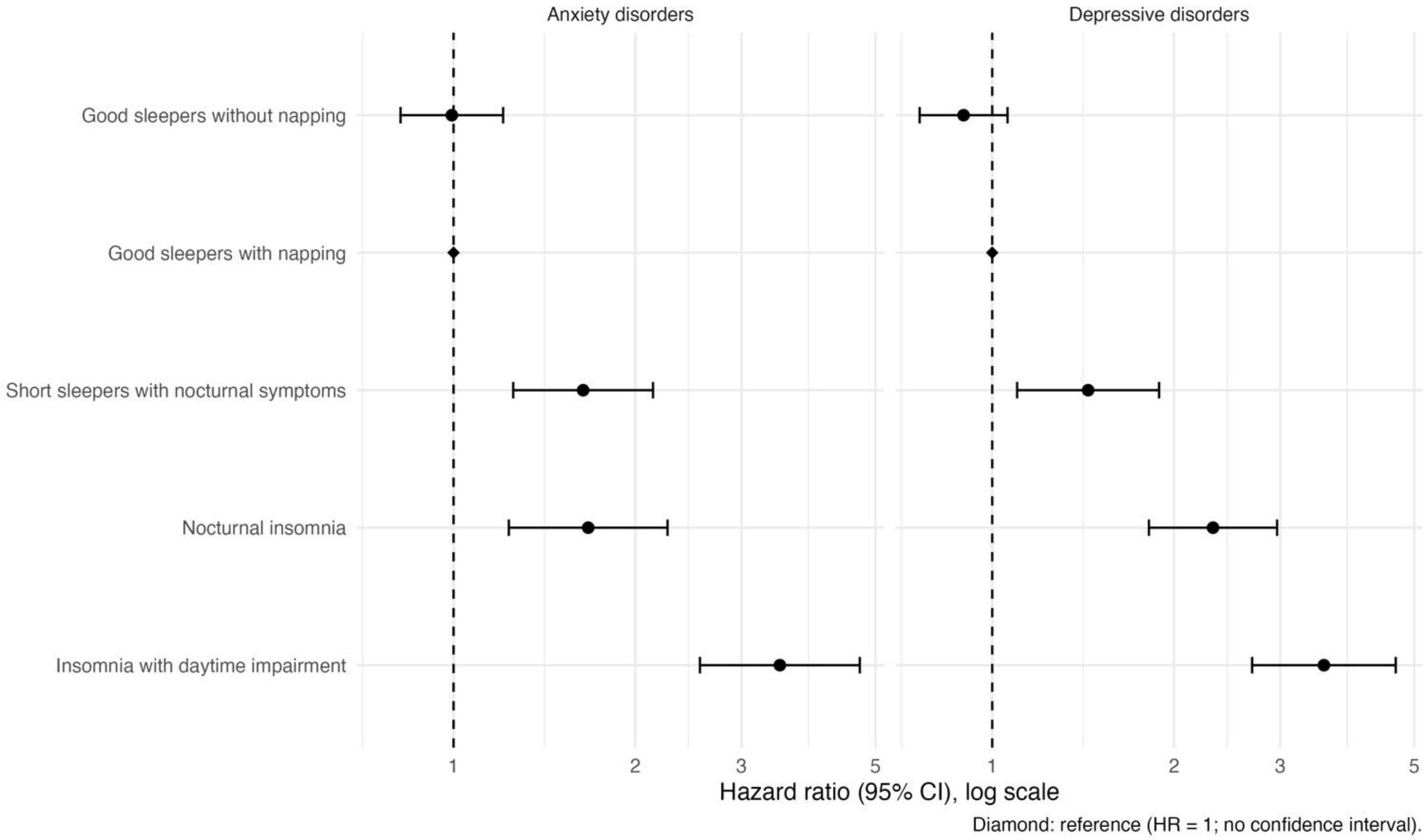

Figure 2. Adjusted hazard ratios for sleep phenotypes and incident depressive and anxiety disorders. Points and horizontal bars show HRs and 95% CIs from Model 2. The diamond marks the reference group (good sleepers with napping, HR = 1). Models used attained age as the time scale, stratified baseline hazards by region and adjusted for sex, education, household income, occupation, marital status and household size.

# Supplementary Tables

## Table S1. Detailed baseline characteristics by latent sleep phenotype

| Characteristic | All | P1 | P2 | P3 | P4 | P5 |
| --- | --- | --- | --- | --- | --- | --- |
| Age, years | 52.03 (10.68) | 51.83 (10.74) | 51.12 (10.44) | 56.31 (10.25) | 53.86 (10.69) | 54.62 (10.36) |
| Women | 302,519 (59%) | 151,899 (55%) | 104,984 (62%) | 20,827 (66%) | 17,351 (67%) | 7,458 (75%) |
| Recruitment region | | | | | | |
| Qingdao (Urban) | 35,508 (6.9%) | 14,003 (5.1%) | 18,597 (11%) | 1,395 (4.4%) | 1,089 (4.2%) | 424 (4.3%) |
| Harbin (Urban) | 57,555 (11%) | 16,903 (6.1%) | 33,058 (20%) | 3,776 (12%) | 1,757 (6.8%) | 2,061 (21%) |
| Haikou (Urban) | 29,685 (5.8%) | 18,785 (6.8%) | 6,454 (3.8%) | 2,120 (6.8%) | 1,944 (7.6%) | 382 (3.8%) |
| Suzhou (Urban) | 53,269 (10%) | 24,757 (8.9%) | 22,696 (13%) | 2,879 (9.2%) | 1,578 (6.1%) | 1,359 (14%) |
| Liuzhou (Urban) | 50,174 (9.8%) | 32,816 (12%) | 10,735 (6.4%) | 2,450 (7.8%) | 3,663 (14%) | 510 (5.1%) |
| Sichuan (Rural) | 55,686 (11%) | 28,512 (10%) | 15,134 (9.0%) | 6,725 (21%) | 3,297 (13%) | 2,018 (20%) |
| Gansu (Rural) | 49,887 (9.7%) | 32,818 (12%) | 11,511 (6.8%) | 2,641 (8.4%) | 1,948 (7.6%) | 969 (9.7%) |
| Henan (Rural) | 63,356 (12%) | 49,419 (18%) | 6,146 (3.6%) | 1,559 (5.0%) | 4,758 (18%) | 1,474 (15%) |
| Zhejiang (Rural) | 57,704 (11%) | 20,147 (7.3%) | 31,053 (18%) | 3,318 (11%) | 2,723 (11%) | 463 (4.7%) |
| Hunan (Rural) | 59,900 (12%) | 38,950 (14%) | 13,175 (7.8%) | 4,501 (14%) | 2,991 (12%) | 283 (2.8%) |
| Highest education | | | | | | |
| No formal school | 95,179 (19%) | 45,108 (16%) | 33,421 (20%) | 8,502 (27%) | 5,623 (22%) | 2,525 (25%) |
| Primary School | 165,186 (32%) | 92,487 (33%) | 48,915 (29%) | 11,908 (38%) | 8,815 (34%) | 3,061 (31%) |
| Middle School | 144,873 (28%) | 81,863 (30%) | 47,126 (28%) | 6,696 (21%) | 6,677 (26%) | 2,511 (25%) |
| High School | 77,510 (15%) | 42,205 (15%) | 27,206 (16%) | 3,226 (10%) | 3,516 (14%) | 1,357 (14%) |
| Technical school / college | 18,265 (3.6%) | 9,326 (3.4%) | 7,286 (4.3%) | 628 (2.0%) | 712 (2.8%) | 313 (3.1%) |
| University | 11,711 (2.3%) | 6,121 (2.2%) | 4,605 (2.7%) | 404 (1.3%) | 405 (1.6%) | 176 (1.8%) |
| Household income | | | | | | |
| <2,500 yuan | 15,539 (3.0%) | 8,397 (3.0%) | 3,438 (2.0%) | 1,809 (5.8%) | 1,189 (4.6%) | 706 (7.1%) |

| Characteristic | All | P1 | P2 | P3 | P4 | P5 |
|---|---|---|---|---|---|---|
| 2,500–4,999 yuan | 34,627 (6.8%) | 20,011 (7.2%) | 8,029 (4.8%) | 3,256 (10%) | 2,207 (8.6%) | 1,124 (11%) |
| 5,000–9,999 yuan | 94,568 (18%) | 56,768 (20%) | 23,815 (14%) | 6,640 (21%) | 5,153 (20%) | 2,192 (22%) |
| 10,000–19,999 yuan | 148,958 (29%) | 82,819 (30%) | 46,672 (28%) | 8,640 (28%) | 8,060 (31%) | 2,767 (28%) |
| 20,000–34,999 yuan | 126,705 (25%) | 62,974 (23%) | 49,563 (29%) | 6,606 (21%) | 5,689 (22%) | 1,873 (19%) |
| ≥35,000 yuan | 92,327 (18%) | 46,141 (17%) | 37,042 (22%) | 4,413 (14%) | 3,450 (13%) | 1,281 (13%) |
| Occupation | | | | | | |
| Agriculture & related workers | 213,924 (42%) | 131,792 (48%) | 52,050 (31%) | 14,335 (46%) | 11,704 (45%) | 4,043 (41%) |
| Factory worker | 72,395 (14%) | 27,207 (9.8%) | 38,874 (23%) | 3,181 (10%) | 2,226 (8.6%) | 907 (9.1%) |
| Administrator / manager | 11,093 (2.2%) | 6,010 (2.2%) | 4,136 (2.5%) | 374 (1.2%) | 420 (1.6%) | 153 (1.5%) |
| Professional / technical | 15,703 (3.1%) | 8,397 (3.0%) | 6,017 (3.6%) | 459 (1.5%) | 598 (2.3%) | 232 (2.3%) |
| Sales & service workers | 25,388 (5.0%) | 11,811 (4.3%) | 11,047 (6.6%) | 1,194 (3.8%) | 905 (3.5%) | 431 (4.3%) |
| Retired | 84,944 (17%) | 45,285 (16%) | 27,154 (16%) | 5,459 (17%) | 4,854 (19%) | 2,192 (22%) |
| House wife / husband | 53,477 (10%) | 27,990 (10%) | 15,978 (9.5%) | 4,677 (15%) | 3,474 (13%) | 1,358 (14%) |
| Self-employed | 13,945 (2.7%) | 7,666 (2.8%) | 5,135 (3.0%) | 474 (1.5%) | 487 (1.9%) | 183 (1.8%) |
| Unemployed | 13,587 (2.6%) | 6,796 (2.5%) | 4,920 (2.9%) | 799 (2.5%) | 763 (3.0%) | 309 (3.1%) |
| Other or not stated | 8,268 (1.6%) | 4,156 (1.5%) | 3,248 (1.9%) | 412 (1.3%) | 317 (1.2%) | 135 (1.4%) |
| Marital status | | | | | | |
| Married | 464,473 (91%) | 254,139 (92%) | 153,069 (91%) | 26,521 (85%) | 22,273 (87%) | 8,471 (85%) |
| Widowed | 36,558 (7.1%) | 17,373 (6.3%) | 11,193 (6.6%) | 4,035 (13%) | 2,763 (11%) | 1,194 (12%) |
| Separated / divorced | 7,942 (1.5%) | 3,677 (1.3%) | 3,034 (1.8%) | 527 (1.7%) | 480 (1.9%) | 224 (2.3%) |
| Never married | 3,751 (0.7%) | 1,921 (0.7%) | 1,263 (0.7%) | 281 (0.9%) | 232 (0.9%) | 54 (0.5%) |
| Household size | 3.79 (1.50) | 3.87 (1.51) | 3.71 (1.44) | 3.65 (1.60) | 3.77 (1.57) | 3.49 (1.52) |
| Reported sleep duration, h | 7.38 (1.37) | 7.79 (1.16) | 7.39 (1.11) | 5.17 (0.93) | 6.38 (1.56) | 5.32 (1.56) |
| Delayed or fitful sleep | 59,702 (12%) | 8,489 (3.1%) | 1,717 (1.0%) | 16,983 (54%) | 25,748 (100%) | 6,765 (68%) |

| Characteristic | All | P1 | P2 | P3 | P4 | P5 |
| --- | --- | --- | --- | --- | --- | --- |
| Early awakening | 54,842 (11%) | 5,384 (1.9%) | 3,196 (1.9%) | 23,521 (75%) | 12,857 (50%) | 9,884 (99%) |
| Sleep medication use | 6,429 (1.3%) | 157 (<0.1%) | 47 (<0.1%) | 31 (<0.1%) | 2,585 (10%) | 3,609 (36%) |
| Daytime impairment due to sleep | 11,808 (2.3%) | 56 (<0.1%) | 0 (0%) | 0 (0%) | 3,596 (14%) | 8,156 (82%) |
| Daytime napping | | | | | | |
| No | 201,443 (39%) | 3 (<0.1%) | 168,559 (100%) | 21,390 (68%) | 6,329 (25%) | 5,162 (52%) |
| Summer only | 204,215 (40%) | 181,346 (65%) | 0 (0%) | 7,992 (25%) | 11,610 (45%) | 3,267 (33%) |
| Usually | 107,066 (21%) | 95,761 (35%) | 0 (0%) | 1,982 (6.3%) | 7,809 (30%) | 1,514 (15%) |
| Snoring frequency | | | | | | |
| No / don't know | 275,107 (54%) | 144,522 (52%) | 91,112 (54%) | 16,288 (52%) | 17,717 (69%) | 5,468 (55%) |
| Sometimes | 124,651 (24%) | 69,321 (25%) | 40,755 (24%) | 7,385 (24%) | 4,986 (19%) | 2,204 (22%) |
| Frequently | 112,966 (22%) | 63,267 (23%) | 36,692 (22%) | 7,691 (25%) | 3,045 (12%) | 2,271 (23%) |
| Baseline depressive symptoms | 15,538 (3.0%) | 6,264 (2.3%) | 3,408 (2.0%) | 2,096 (6.7%) | 2,291 (8.9%) | 1,479 (15%) |
| Baseline anxiety symptoms | 12,394 (2.4%) | 6,377 (2.3%) | 2,276 (1.4%) | 1,089 (3.5%) | 1,426 (5.5%) | 1,226 (12%) |

Note: Values are mean (SD) or n (%). P1, good sleepers with napping; P2, good sleepers without napping; P3, short sleepers with nocturnal symptoms; P4, nocturnal insomnia; P5, insomnia with daytime impairment. Total N=512,724. Education, income, occupation, marital status and recruitment region are labeled according to the CKB value definitions. Household income categories are in Chinese yuan. Percentages may not sum to 100 due to rounding.

# Table S2. Latent class model fit and classification diagnostics

| Measure | Model solution / phenotype | | | | | |
|---|---|---|---|---|---|---|
| **Model selection (screening and final refit)** | | | | | | |
| **Classes** | **2** | **3** | **4** | **5** | **6** | **5 (final)** |
| Log L | -1,781,076 | -1,775,699 | -1,773,786 | -1,772,845 | -1,772,225 | -1,772,801 |
| AIC | 3,562,194 | 3,551,462 | 3,547,659 | 3,545,798 | 3,544,579 | 3,545,710 |
| BIC | 3,562,428 | 3,551,819 | 3,548,138 | 3,546,400 | 3,545,304 | 3,546,312 |
| Entropy | 0.842 | 0.779 | 0.713 | 0.708 | 0.717 | 0.739 |
| Smallest (%) | 12.60 | 7.07 | 5.49 | 1.95 | 1.65 | 1.94 |
| Min mean P | 0.951 | 0.802 | 0.724 | 0.683 | 0.575 | 0.643 |
| Replicated | 4 | 1 | 1 | 1 | 1 | 1 |
| **Five-class posterior classification and conditional probabilities** | | | | | | |
| **Measure** | **P1** | **P2** | **P3** | **P4** | **P5** | |
| n | 277,110 | 168,559 | 31,364 | 25,748 | 9,943 | |
| Mean max P | 0.918 | 0.787 | 0.656 | 0.643 | 0.810 | |
| Median max P | 0.931 | 0.811 | 0.584 | 0.561 | 0.790 | |
| P ≥0.70 (%) | 97.0 | 96.0 | 45.8 | 38.9 | 68.1 | |
| P ≥0.80 (%) | 89.3 | 74.7 | 27.8 | 29.1 | 47.5 | |
| **Model-estimated conditional response probabilities (%)** | | | | | | |
| Sleep duration ≤6 hours | 10.1 | 18.2 | 98.6 | 53.9 | 76.8 | |
| Sleep duration 7–9 hours | 82.1 | 79.7 | 1.4 | 43.3 | 21.9 | |
| Sleep duration >9 hours | 7.8 | 2.1 | 0.0 | 2.8 | 1.2 | |
| Delayed/fitful sleep | 2.1 | 1.8 | 36.4 | 99.4 | 64.8 | |
| Early awakening | 2.2 | 2.1 | 50.5 | 45.0 | 96.4 | |
| Sleep medication use | 0.1 | 0.0 | 0.1 | 10.4 | 21.9 | |
| Daytime impairment | 0.0 | 0.0 | 0.0 | 15.7 | 49.4 | |
| Usually naps | 32.6 | 0.4 | 12.6 | 23.3 | 17.3 | |
| Summer-only naps | 57.3 | 8.8 | 31.9 | 40.7 | 33.6 | |
| No daytime naps | 10.1 | 90.8 | 55.5 | 36.0 | 49.2 | |
| Frequent snoring | 23.0 | 21.0 | 23.1 | 16.3 | 21.7 | |
| Sometimes snores | 25.1 | 23.6 | 22.8 | 23.1 | 22.1 | |
| No/unknown snoring | 51.9 | 55.4 | 54.1 | 60.6 | 56.2 | |

Note: N = 512,724 participants with 395 distinct response patterns. Screening models used 50 random starts, and the final five-class model used 200. Replicated, number of starts reaching the best log likelihood. P, highest posterior class-membership probability. P1–P5 are defined in Table S1. The six-class model had a lower BIC, but five classes were retained for interpretability and better class-specific classification quality. Conditional probabilities are model estimates, not observed proportions. Multinomial categories sum to 100% within each class, subject to rounding.

## Table S3. Sensitivity analyses of sleep phenotype associations with incident depressive and anxiety disorders

| Phenotype | Primary Model 2 | 2-year landmark | Excluded baseline symptoms | Pseudo-class pooled |
| --- | --- | --- | --- | --- |
| Depressive disorders | | | | |
| Good sleepers without napping | 0.90 (0.76–1.06) | 0.89 (0.75–1.06) | 0.92 (0.77–1.09) | 0.92 (0.75–1.13) |
| Short sleepers with nocturnal symptoms | 1.44 (1.10–1.89) | 1.43 (1.07–1.89) | 1.43 (1.07–1.90) | 1.32 (0.98–1.76) |
| Nocturnal insomnia | 2.32 (1.82–2.96) | 2.34 (1.81–3.02) | 2.35 (1.82–3.04) | 2.27 (1.73–2.97) |
| Insomnia with daytime impairment | 3.54 (2.69–4.66) | 3.58 (2.70–4.75) | 3.25 (2.39–4.43) | 2.85 (2.12–3.82) |
| Anxiety disorders | | | | |
| Good sleepers without napping | 0.99 (0.82–1.21) | 1.01 (0.83–1.23) | 1.00 (0.82–1.22) | 0.98 (0.77–1.23) |
| Short sleepers with nocturnal symptoms | 1.64 (1.26–2.14) | 1.71 (1.31–2.24) | 1.67 (1.27–2.19) | 1.46 (1.08–1.99) |
| Nocturnal insomnia | 1.67 (1.23–2.26) | 1.69 (1.24–2.29) | 1.69 (1.23–2.30) | 1.86 (1.35–2.56) |
| Insomnia with daytime impairment | 3.47 (2.56–4.71) | 3.49 (2.56–4.74) | 3.37 (2.43–4.67) | 2.65 (1.88–3.72) |

Note: Values are HRs (95% CIs). Reference: good sleepers with napping. All models adjusted for sex, education, household income, occupation, marital status and household size, with attained age as the time scale and region-stratified baseline hazards. The 2-year landmark analysis began follow-up among those still at risk two years after baseline. Baseline symptom exclusion was outcome-specific. Pseudo-class estimates were pooled across 20 draws of class membership from posterior probabilities to account for classification uncertainty.

# Table S4. Individual sleep dimensions and incident disorders in fully adjusted Cox models

| Exposure and contrast | Depression HR (95% CI) | Holm P | Anxiety HR (95% CI) | Holm P |
| --- | --- | --- | --- | --- |
| Sleep duration | | | | |
| ≤6 versus 7–9 hours | 1.48 (1.27–1.72) | <0.001 | 1.66 (1.41–1.96) | <0.001 |
| >9 versus 7–9 hours | 0.86 (0.60–1.24) | — | 1.00 (0.64–1.55) | — |
| Delayed/fitful sleep | | | | |
| Yes versus no | 2.12 (1.79–2.51) | <0.001 | 1.80 (1.49–2.18) | <0.001 |
| Early awakening | | | | |
| Yes versus no | 1.92 (1.60–2.29) | <0.001 | 1.69 (1.39–2.05) | <0.001 |
| Sleep medication use | | | | |
| Yes versus no | 6.96 (5.56–8.70) | <0.001 | 4.42 (3.24–6.01) | <0.001 |
| Daytime impairment | | | | |
| Yes versus no | 2.61 (1.98–3.44) | <0.001 | 2.34 (1.73–3.17) | <0.001 |
| Daytime naps | | | | |
| Summer only versus none | 1.07 (0.89–1.28) | 1.000 | 0.93 (0.76–1.12) | 0.580 |
| Usually versus none | 0.96 (0.79–1.17) | — | 1.06 (0.83–1.34) | — |
| Snoring | | | | |
| Sometimes versus no/unknown | 1.08 (0.92–1.28) | 1.000 | 0.91 (0.75–1.10) | 0.497 |
| Frequently versus no/unknown | 1.06 (0.89–1.26) | — | 0.85 (0.69–1.04) | — |

Note: Each sleep indicator was fitted in a separate Cox model adjusted as in primary Model 2. Holm-adjusted P values relate to omnibus likelihood-ratio tests for each full indicator, not to the individual contrast in that row. Holm adjustment was applied across seven indicator tests separately for each outcome. Reference categories are stated in each contrast.

## Table S5. Proportional hazards diagnostics for the primary Cox models

| Model term | Depression $\chi^2$ (df) | P | Anxiety $\chi^2$ (df) | P |
| --- | --- | --- | --- | --- |
| Sleep phenotype | 0.65 (4) | 0.958 | 1.39 (4) | 0.847 |
| Sex | 1.41 (1) | 0.235 | 2.07 (1) | 0.150 |
| Education | 6.15 (5) | 0.292 | 6.01 (5) | 0.305 |
| Household income | 0.67 (5) | 0.985 | 6.96 (5) | 0.224 |
| Occupation | 11.40 (9) | 0.249 | 14.49 (9) | 0.106 |
| Marital status | 8.85 (3) | 0.031 | 2.90 (3) | 0.408 |
| Household size | 2.34 (1) | 0.126 | 1.12 (1) | 0.290 |
| Global test | 31.77 (28) | 0.284 | 37.74 (28) | 0.103 |

Note: Tests are based on scaled Schoenfeld residuals (Kaplan–Meier transformation). The sleep phenotype term and the global model test did not violate the proportional hazards assumption at the 0.05 level for either outcome. The marital status term in the depression model had $P = 0.031$. Individual covariate tests and global tests address different questions.

# Table S6. Extended covariate adjustment, combined-endpoint sensitivity analysis and full-cohort audit of outcome endpoint definitions

| Measure | Depressive disorders | | Anxiety disorders | |
|---|---|---|---|---|
| **Cox models on identical complete-case samples** | | | | |
| **Phenotype** | **Model 2** | **Extended** | **Model 2** | **Extended** |
| Good sleepers with napping | Reference | Reference | Reference | Reference |
| Good sleepers without napping | 0.90 (0.76–1.06) | 0.90 (0.76–1.06) | 0.99 (0.82–1.21) | 0.99 (0.82–1.21) |
| Short sleepers with nocturnal symptoms | 1.44 (1.10–1.89) | 1.44 (1.09–1.88) | 1.64 (1.26–2.14) | 1.62 (1.24–2.12) |
| Nocturnal insomnia | 2.32 (1.82–2.96) | 2.31 (1.81–2.95) | 1.67 (1.23–2.26) | 1.67 (1.24–2.27) |
| Insomnia with daytime impairment | 3.54 (2.69–4.66) | 3.48 (2.64–4.58) | 3.47 (2.56–4.71) | 3.46 (2.55–4.70) |
| **Model 2 with the combined endpoint (512,723 participants, 864 depression events), HR (95% CI)** | | | | |
| Good sleepers with napping | Reference | | — | |
| Good sleepers without napping | 0.89 (0.75–1.05) | | — | |
| Short sleepers with nocturnal symptoms | 1.37 (1.05–1.80) | | — | |
| Nocturnal insomnia | 2.34 (1.85–2.97) | | — | |
| Insomnia with daytime impairment | 3.53 (2.69–4.62) | | — | |
| **Full-cohort endpoint audit (N = 512,724), n** | | | | |
| Combined endpoint records | 864 | | 639 | |
| OINC records (events in main analysis) | 832 | | 639 | |
| Combined records without OINC | 32 | | 0 | |
| ODA records | 39 | | 0 | |
| ODU records | 6 | | 0 | |
| Combined records dated on or before baseline | 0 | | 0 | |
| Combined records with missing date | 0 | | 0 | |
| No combined endpoint record | 511,860 | | 512,085 | |

Note: Values in the upper panel are HRs (95% CIs). Model 2 adjusted for sex, education, household income, occupation, marital status and household size. Extended models additionally adjusted for chronic pain, healthcare coverage and passive-smoking frequency. Both models used attained age as the time scale and region-stratified baseline hazards. Each model included 512,723 participants, with 832 depressive disorder events and 639 anxiety disorder events. Extended adjustment did not change the sample. Reference: good sleepers with napping. The middle panel refits Model 2 for depressive disorders with the combined endpoint as the outcome (512,723 participants, 864 events). It was not repeated for anxiety disorders because the two anxiety endpoints were identical (—, not applicable). The endpoint audit in the lower panel used the full baseline cohort (N = 512,724). Its values are counts, not model estimates, and each count spans the paired Model 2 and Extended columns. OINC, incident events from routine disease reporting and health insurance records, used in the main analysis. ODA, death records listing the disorder as any cause of death. ODU, death records listing the disorder as the final underlying cause. Combined, any of these sources. For depressive disorders, the 864 combined records comprised 825 OINC-only records, 7 OINC and ODA records, 26 ODA-only records, and 6 ODA and ODU records. All 832 OINC events were therefore included in the combined endpoint, which contained 32 additional records. All 6 ODU records also had an ODA record. For anxiety disorders, all 639 combined records were OINC records. The audit cannot establish the absence of lifetime or unrecorded psychiatric disorders.

# Table S7. Cross-sectional associations of sleep phenotypes with baseline self-reported psychological symptoms

| Phenotype | N | Depressed mood | Persistent anxiety | Depressive symptom cluster | Anxiety symptom cluster |
| --- | --- | --- | --- | --- | --- |
| Good sleepers with napping | 277,110 | 5,890 (2.13)<br>Reference | 1,092 (0.39)<br>Reference | 6,264 (2.26)<br>Reference | 6,377 (2.30)<br>Reference |
| Good sleepers without napping | 168,559 | 3,276 (1.94)<br>0.87 (0.83–0.91) | 525 (0.31)<br>0.96 (0.86–1.07) | 3,408 (2.02)<br>0.87 (0.83–0.91) | 2,276 (1.35)<br>0.69 (0.65–0.72) |
| Short sleepers with nocturnal symptoms | 31,364 | 1,976 (6.30)<br>3.11 (2.95–3.29) | 333 (1.06)<br>2.96 (2.61–3.37) | 2,096 (6.68)<br>3.16 (3.00–3.34) | 1,089 (3.47)<br>1.49 (1.39–1.59) |
| Nocturnal insomnia | 25,748 | 2,165 (8.41)<br>4.08 (3.87–4.30) | 524 (2.04)<br>5.32 (4.78–5.91) | 2,291 (8.90)<br>4.11 (3.91–4.33) | 1,426 (5.54)<br>2.56 (2.41–2.72) |
| Insomnia with daytime impairment | 9,943 | 1,411 (14.19)<br>7.18 (6.73–7.67) | 518 (5.21)<br>12.07 (10.80–13.50) | 1,479 (14.87)<br>7.29 (6.84–7.77) | 1,226 (12.33)<br>4.74 (4.43–5.07) |
| Overall | 512,724 | 14,718 (2.87)<br>— | 2,992 (0.58)<br>— | 15,538 (3.03)<br>— | 12,394 (2.42)<br>— |

Note: Each cell shows cases (% within phenotype) on the first line and the adjusted OR (95% CI) on the second line. —, not applicable. All four models included 512,724 participants with complete data and adjusted for baseline age, sex, education, household income, occupation, marital status, household size and region. Holm-adjusted omnibus likelihood-ratio tests were significant for all four outcomes ($p < 0.001$). Outcomes are self-reported baseline symptoms, not incident clinical disorders. Symptom clusters indicate the presence of any component symptom and are not diagnostic scales.

# Table S8. Refitted six-class solution: fit, profiles, overlap and prospective associations

| Measure | Model comparison / class-specific values | | | | | |
| --- | --- | --- | --- | --- | --- | --- |
| **Fit comparison of final refits** | | | | | | |
| **Fit statistic** | **Five classes** | | | **Six classes** | | |
| Participants | 512,724 | | | 512,724 | | |
| Unique response patterns | 395 | | | 395 | | |
| Estimated parameters | 54 | | | 65 | | |
| Log likelihood | -1,772,800.79 | | | -1,772,054.86 | | |
| AIC | 3,545,709.59 | | | 3,544,239.73 | | |
| BIC | 3,546,311.55 | | | 3,544,964.32 | | |
| CAIC | 3,546,365.55 | | | 3,545,029.32 | | |
| Sample-size adjusted BIC | 3,546,139.94 | | | 3,544,757.74 | | |
| Entropy | 0.739 | | | 0.757 | | |
| Smallest assigned class, n (%) | 9,943 (1.94) | | | 5,583 (1.09) | | |
| Largest assigned class, % | 54.05 | | | 55.06 | | |
| Minimum class mean posterior probability | 0.643 | | | 0.592 | | |
| Mean of class mean posterior probabilities | 0.763 | | | 0.744 | | |
| Converged random starts / total | 200/200 | | | 200/200 | | |
| Best log likelihood replicated, n | 1 | | | 1 | | |
| Gap to next-best log likelihood | 39.38 | | | 72.34 | | |
| **Six-class sizes, adjusted associations and conditional probabilities** | | | | | | |
| **Measure** | **Class 1** | **Class 2** | **Class 3** | **Class 4** | **Class 5** | **Class 6** |
| Assigned n (%) | 7,305 (1.42) | 40,996 (8.00) | 11,055 (2.16) | 282,315 (55.06) | 5,583 (1.09) | 165,470 (32.27) |
| Depressive disorders, HR (95% CI) | 4.33 (3.27–5.72) | 1.40 (1.09–1.80) | 3.07 (2.28–4.14) | Reference | 1.81 (1.09–3.00) | 0.903 (0.764–1.07) |
| Anxiety disorders, HR (95% CI) | 3.90 (2.82–5.41) | 1.65 (1.29–2.11) | 1.65 (1.05–2.57) | Reference | 2.09 (1.29–3.38) | 1.00 (0.823–1.22) |
| **Model-estimated conditional response probabilities (%)** | | | | | | |
| Short sleep | 93.0 | 93.2 | 42.3 | 10.8 | 68.2 | 22.2 |
| Normal-duration sleep | 6.6 | 6.8 | 53.8 | 81.6 | 30.8 | 77.8 |
| Long sleep | 0.4 | 0.0 | 3.9 | 7.7 | 1.0 | 0.0 |
| Delayed/fitful sleep | 96.6 | 51.2 | 98.2 | 2.1 | 0.2 | 2.4 |
| Early awakening | 79.3 | 49.1 | 54.1 | 1.6 | 100.0 | 1.3 |
| Sleep medication use | 27.6 | 0.3 | 11.6 | 0.1 | 6.9 | 0.0 |
| Daytime impairment | 51.1 | 0.0 | 19.0 | 0.0 | 21.9 | 0.0 |
| Usually naps | 12.6 | 12.4 | 28.6 | 28.2 | 16.4 | 0.1 |
| Summer-only naps | 23.8 | 31.1 | 46.7 | 52.0 | 40.7 | 4.2 |
| No napping | 63.5 | 56.4 | 24.7 | 19.8 | 42.9 | 95.7 |
| Frequent snoring | 18.4 | 19.5 | 18.3 | 22.9 | 28.0 | 20.7 |

| **Measure** | **Model comparison / class-specific values** | | | | | |
| --- | --- | --- | --- | --- | --- | --- |
| **Overlap: assigned five-class phenotype by assigned six-class class, n (row %)** | | | | | | |
| **Five-class phenotype** | **Class 1** | **Class 2** | **Class 3** | **Class 4** | **Class 5** | **Class 6** |
| Good sleepers with napping | 0<br>(0.0) | 0<br>(0.0) | 0<br>(0.0) | 277,110<br>(100.0) | 0<br>(0.0) | 0<br>(0.0) |
| Good sleepers without napping | 0<br>(0.0) | 0<br>(0.0) | 0<br>(0.0) | 5,027<br>(3.0) | 624<br>(0.4) | 162,908<br>(96.6) |
| Short sleepers with nocturnal symptoms | 0<br>(0.0) | 29,524<br>(94.1) | 0<br>(0.0) | 0<br>(0.0) | 1,840<br>(5.9) | 0<br>(0.0) |
| Nocturnal insomnia | 1,321<br>(5.1) | 11,472<br>(44.6) | 10,234<br>(39.7) | 159<br>(0.6) | 0<br>(0.0) | 2,562<br>(10.0) |
| Insomnia with daytime impairment | 5,984<br>(60.2) | 0<br>(0.0) | 821<br>(8.3) | 19<br>(0.2) | 3,119<br>(31.4) | 0<br>(0.0) |
| Overall | 7,305<br>(1.4) | 40,996<br>(8.0) | 11,055<br>(2.2) | 282,315<br>(55.1) | 5,583<br>(1.1) | 165,470<br>(32.3) |

Note: Both models used the same 512,724 participants and 395 response patterns, and both final fits used 200 random starts. The six-class model had a lower BIC (difference 1,347.23) and higher entropy, but lower minimum and mean class-level posterior probabilities. The best log likelihood was not replicated in either model. Cox models were adjusted as in Model 2. Class 4 was chosen as the reference because it had the lowest summed probability of adverse responses, a choice made without reference to outcomes. Class labels describe the conditional probabilities and are not clinical diagnoses. Class 1, short sleep with broad insomnia symptoms. Class 2, short sleep with nocturnal symptoms. Class 3, delayed or fitful sleep predominant. Class 4, low disturbance with more napping. Class 5, early awakening predominant. Class 6, low disturbance with little napping. Conditional probabilities refer to latent classes, not to the observed proportions of assigned participants. For snoring, only the probability of frequent snoring is shown. Assigned counts, percentages and overlap cells (n, row %) were calculated from the five-to-six-class cross-tabulation. Omitted combinations were zero. Overall percentages use $N = 512,724$. Of class 1 members, 81.9% had been assigned to insomnia with daytime impairment in the five-class model. Of that five-class group, 60.2% moved to class 1 and 31.4% to class 5. These are reassignments under two models fitted to the same baseline data, not changes over time.